\documentclass[aps,twocolumn,floatfix,footinbib,notitlepage,superscriptaddress,showpacs,dvipsnames]{revtex4-2}

\usepackage{lineno}
\usepackage[onehalfspacing]{setspace}
\usepackage{graphicx,wrapfig}
\usepackage{xspace, units}
\usepackage{amssymb, amsmath, amsfonts}
\usepackage[utf8]{inputenc}
\usepackage[T1]{fontenc}
\usepackage{mathtools}
\usepackage{arydshln}

\usepackage{xcolor}
\usepackage{multirow}
\usepackage{bbm}
\usepackage[normalem]{ulem}
\usepackage{units}
\usepackage{float}
\usepackage{bm}

\def\tsc#1{\csdef{#1}{\textsc{\lowercase{#1}}\xspace}}
\tsc{WGM}
\tsc{QE}
\newcommand{\revcom}[1]{{\color{black}#1}}
\usepackage{pdftexcmds}

\DeclareFontFamily{U}{cbgreek}{}
\DeclareFontShape{U}{cbgreek}{m}{n}{
	<-6>    grmn0500
	<6-7>   grmn0600
	<7-8>   grmn0700
	<8-9>   grmn0800
	<9-10>  grmn0900
	<10-12> grmn1000
	<12-17> grmn1200
	<17->   grmn1728
}{}
\DeclareFontShape{U}{cbgreek}{bx}{n}{
	<-6>    grxn0500
	<6-7>   grxn0600
	<7-8>   grxn0700
	<8-9>   grxn0800
	<9-10>  grxn0900
	<10-12> grxn1000
	<12-17> grxn1200
	<17->   grxn1728
}{}

\DeclareRobustCommand{\Qoppa}{%
	\text{\usefont{U}{cbgreek}{\normalorbold}{n}\symbol{21}}%
}
\makeatletter
\newcommand{\normalorbold}{%
	\ifnum\pdf@strcmp{\math@version}{bold}=\z@ bx\else m\fi
} 

\begin{document}

\title{Prevalence of rhythmic brain oscillations in EEG dynamics}

\author{Max Potratzki}
\email{Max.Potratzki@ukbonn.de}
\affiliation{Department of Epileptology, University of Bonn Medical Center, 53127~Bonn, Germany}
\affiliation{Helmholtz Institute for Radiation and Nuclear Physics, University of Bonn, 53115~Bonn, Germany}
\author{Manuel Adams}
\email{Manuel.Adams@ukbonn.de}
\affiliation{Department of Epileptology, University of Bonn Medical Center, 53127~Bonn, Germany}
\affiliation{Helmholtz Institute for Radiation and Nuclear Physics, University of Bonn, 53115~Bonn, Germany}
\author{Timo Bröhl}
\email{timo.broehl@uni-bonn.de}
\affiliation{Department of Epileptology, University of Bonn Medical Center, 53127~Bonn, Germany}
\affiliation{Helmholtz Institute for Radiation and Nuclear Physics, University of Bonn, 53115~Bonn, Germany}
\author{Klaus Lehnertz}
\email{klaus.lehnertz@ukbonn.de}
\affiliation{Department of Epileptology, University of Bonn Medical Center, 53127~Bonn, Germany}
\affiliation{Helmholtz Institute for Radiation and Nuclear Physics, University of Bonn, 53115~Bonn, Germany}
\affiliation{Interdisciplinary Center for Complex Systems, University of Bonn, 53175~Bonn, Germany}
\date{\today}%

\begin{abstract}
Oscillatory brain dynamics has been studied extensively for a century using electroencephalography, and  spatial and temporal characteristics of oscillations have been linked to a variety of physiological and pathophysiological conditions.
The underlying recordings are either ongoing  electroencephalograms (EEGs) usually of short duration (seconds to minutes) or are obtained during perturbation experiments such as evoked or event-related activities.
With modern acquisition systems that allow continuous recordings over days to weeks and beyond, there is an increasing research focus into non-oscillatory brain dynamics, which possibly constitutes the major part of EEG recordings.
We aim at adding to the current discussion about the relevance of oscillatory and non-oscillatory brain dynamics and investigated the frequency with which periodic or quasiperiodic oscillatory brain dynamics occurs at which brain site over extended periods of time. To this end, we use our recently proposed metric circulance that sensitively and robustly positions time series along a continuous spectrum from periodicity to randomness. 
Investigating multi-day EEG recordings from nine subjects with and without disorders of the central nervous system, we observe \revcom{sustained} oscillatory brain dynamics predominantly over bilateral temporo-parieto-occipital brain regions, however, with an overall frequency of only a few percent. 
The sparseness of \revcom{sustained} periodic or quasiperiodic brain dynamics calls for reconsidering its claimed relevance.
\end{abstract}

\maketitle
\frenchspacing

\section{Introduction}
\label{sect:intro}
%
Oscillations and rhythms are fundamental of living systems~\citep{Webb1959,Pittendrigh1961,Halberg1969,Aschoff1981,Glass1988,Lloyd1993,Danoe1999,Glass2001,BellPedersen2005,Nakajima2005,Dibner2010,Fang2019,Bass2024}, and interest in such dynamics has been traced back to 650 BC to the Greek poet Archilochus of Paros, who in one of his fragments wrote ``Recognize what rhythm governs man''~\citep{Aschoff1974}.
In the human organism, period durations of rhythms can span eleven orders of magnitude ($10^{-3}-10^8$ s)~\citep{Hildebrandt1991}, and oscillations can be observed on virtually all spatial scales --~ranging from molecules and cells~\citep{Goldbeter1997,Kruse2005,Kholodenko2006,Aon2008,Colwell2011} to large organ systems such as the respiratory system~\citep{Bates2011}, the immune system~\citep{Stark2007}, the heart~\citep{Klabunde2011} and the brain~\citep{Buzsaki2006}.

Oscillatory large scale brain dynamics is known since the early works of Hans Berger on the human electroencephalogram (EEG)~\citep{Berger1929}.
Most prominent oscillations can be observed in the frequency range between 0.5 and 100 Hz, and this range comprises the $\delta$-band [0.5-4 Hz), the $\vartheta$-band [4-7 Hz), the $\alpha$-band [8-13 Hz), the $\beta$-band [13-30 Hz) , and the $\gamma$-band [30-80 Hz). 
The various brain rhythms are thought to represent synchronized activity over a network of neurons 
and with the rhythms' spatial distributions along the scalp not only indicate states of wakefulness, sleep, and cognitive function but also brain dysfunction~\citep{niedermeyerlopesdasilva1993}.
Particularly oscillations at even higher frequencies (80-600 Hz; ripples and fast ripples) are considered markers of epileptogenic tissue in subjects with epilepsy~\citep{Herlopian2024}, but these oscillations may also play a role in sensorimotor and cognitive function. 
One hundred years after Berger's first observations of rhythmic EEG activity, EEG oscillations --~either spontaneous or evoked~-- are critical to understanding brain function, with wide-ranging applications in both research and clinical contexts~\citep{engel2001dynamic,yao2020permutation,Mushtaq2024,cai2026entropy}.

Characterizing solely oscillations, however, may not be sufficient to gain deeper insights into the intricate dynamics of a complex system such as the human brain.    
Indeed, arrhythmic/non-oscillatory/aperiodic brain dynamics constitutes a significant, if not the major, part of EEG recordings~\citep{Bedard2006,Miller2009,Milstein2009,Chialvo2010,He2010,He2014,Jones2016,Lehnertz2021} and exhibits a power spectrum that follows a power-law: $P \propto f^{-\eta}$, with the exponent $\eta$ ranging between 1 and 3~\citep{Marom2010,lehnertz2017}. 
Such a behavior is indicative of scale-free dynamics, an intrinsic feature of many
complex processes in nature~\citep{Munoz2018}. 
Despite decades of research in the field of EEG analysis using different methods from various subfields of physics, mathematics, and signal processing, it is only recently that research into parameterizing brain dynamics into periodic and aperiodic components and understanding the neurophysiological basis for the latter has gained strong momentum~\citep{Donoghue2020,Gerster2022,Wilson2022,Brake2024,Donoghue2025}.
Such a parametrization might be cumbersome and prone to biases, given that the frequency with which oscillations occur varies depending on a number of factors, such as degree of alertness, mental exertion, and brain region, to name just a few.
Moreover, brain rhythms represent rather brief bouts of activity that are repeated intermittently.

The terms \textit{oscillations} and \textit{rhythms} --~when referring to the human brain~-- are often used synonymously, which might be misleading: An oscillation describes a repetitive temporal deviation of a state variable of a system. 
Generally, an oscillation can be periodic, quasiperiodic, or chaotic. 
The term rhythm refers to any regular recurring motion or pattern in time. 
This describes a wide variety of cyclical phenomena having a periodicity or frequency. 
A rhythm is thus a periodic oscillation\revcom{, but not all oscillations are rhythmic.}
To date, we lack reliable estimates of how often periodic brain oscillations occur during the daily cycle.

Here, we address these issues and probe the occurrence of \revcom{sustained} oscillations in long-lasting EEG recordings using our recently proposed metric circulance~\citep{Potratzki2026} that sensitively and robustly positions time series along a continuous spectrum from periodicity to randomness.

\section{Methods}
\label{sect:methods}
\subsection{EEG data}
\label{sect:EEG}
For our investigations, we make use of continuous, multi-day (2 to 7 days) scalp EEG recordings from nine subjects (three females, age 18~--~81 years) that participated in earlier studies~\citep{Lehnertz2021,Broehl2023,Adams2026}. 
Seven subjects demonstrated with and two subjects without disorders of the central nervous system.
All subjects signed informed consent that their data could be used and published for research purposes after being provided with written information and being given the opportunity to ask further questions. 
The studies were approved by the ethics committee of the University of Bonn and were conducted adhering to the principles outlined in the Declaration of Helsinki.

EEG data were continuously recorded (sampling rate \unit[256]{Hz}; 16 bit analog-to-digital converter) from 19 electrodes placed according to the International 10-20 system~\citep{Seeck2017}, and electrode Cz served as physical reference.
We visually inspected all recordings for strong artifacts (e.g. subject movements or amplifier saturation) and excluded such data from further analyses.

\subsection{Estimating circulance of an EEG time series}
\label{sect:circ}
Circulance $\Qoppa$ is a scalar measure, which captures the extent of temporal regularity or irregularity that is encoded in the topology of a directed ordinal pattern transition network (OPTN;~\citep{small2013complex,mccullough2015time}) derived from a time series.
Circulance positions a time series along a spectrum ranging from periodicity ($\Qoppa$ small), over quasiperiodicity and chaoticity towards stochasticity ($\Qoppa$ large)~\citep{Potratzki2026}.

Here, we estimate circulance for the data from each recording site in a time-resolved manner. 
To do so, we subdivide the days of EEG recordings in non-overlapping time series segments consisting of $N$ data points. 
We then derive an OPTN for each segment by dividing it into partitions of size $d$ (embedding dimension), where the elements of each partition are separated by $\tau$ time steps (embedding delay).
We obtain an ordinal pattern from a partition by rank ordering its $d$ elements, which yields the unity ordinal pattern $(0,1,\dots,d-1)$ or one of its permutations~\citep{bandt2002permutation}. 
\revcom{Identical amplitude values are treated on a first-come, first-served basis.}
Iterating through the entire segment yields a sequence of ordinal patterns, from which we construct an OPTN by assigning each distinct ordinal pattern a vertex, ensuring that no pattern is associated with more than one vertex.
A vertex connects to another if their corresponding ordinal patterns appear consecutively in the sequence.
The resulting OPTN is a directed graph with at most $d!$ vertices.
Transitions from one ordinal pattern onto itself are not considered, avoiding self-loops in the OPTN, since they do not represent a change in the prevailing dynamics.

Now, one can easily imagine that a periodic dynamics leads to a repetitive sequence of ordinal patterns, which corresponds to an OPTN that takes the form of a cordless cycle.
The more irregular the dynamics the larger the deviation from such a cordless cycle, which is reflected by an increase in the number of different in- and out-degrees of an OPTN's vertices.
Circulance quantifies the deviation from periodicity as the intersection of the in- and out-degree distributions, thereby minimizing the impact of the choice of the embedding delay (see~\citet{Potratzki2026} for details). 
$\Qoppa = 1$ indicates periodicity and increasing values indicate quasiperiodicity and chaoticity up to stochastic dynamics for which $\Qoppa$ becomes maximum.
This maximum value depends on the embedding dimension $d$ and the number of data points $N$ and will serve as a second reference point in addition to $\Qoppa = 1$ when interpreting the results from estimating circulance~\citep{pessa2019characterizing}.
Taking into account the brain's nonstationarity\citep{lehnertz2017}, we here choose a segment length of $N=5120$ data points which corresponds to a segment duration of \unit[20]{s}. 
Following~\citet{Potratzki2026}, this choice leads to an embedding dimension $d=5$.
\revcom{For a given time series segment, OPTNs are constructed for a range of possible values of the embedding delay $\tau$.
The value of circulance is determined by the OPTN that has the least number of different in- and out-degrees.
Note that the embedding delay $\tau$ is possibly different for different time series segments~\citep{gonzalez2022low} (see~\citep{Potratzki2026} for details).}

\begin{figure*}
	\centering
	\includegraphics[width=\linewidth]{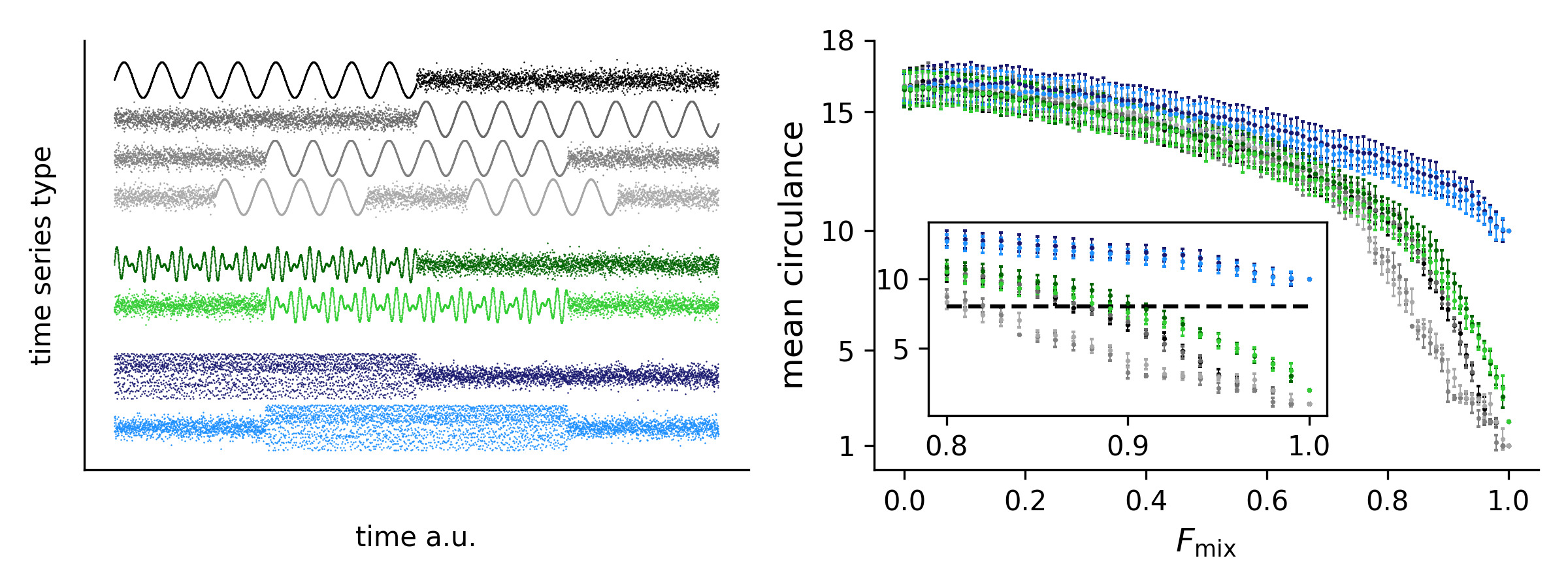}
	\caption{Left: Exemplary time series of concatenations of stochastic dynamics with periodic (grayish), quasiperiodic (greenish), and chaotic dynamics (blueish) of varying durations (fraction $F_{\mathrm{mix}}$ of total number of data points $N$) and positions within a segment of fixed duration. 
		Right: Mean circulance values of 100 realizations of time series of mixed dynamics with different occupancy rates $F_{\mathrm{mix}}$ of non-stochastic dynamics (error bars denote standard deviations over realizations). We use $\Qoppa \in [1,8)$ as indication for periodic/quasiperiodic oscillations (cf. inset).}
	\label{fig:mixed_dyn_circ_v5}
\end{figure*}

Since the literature does not allow for clear conclusions about the duration of brain oscillations in EEG time series, we must assume that mixed dynamics --~potentially consisting of dynamics across the whole spectrum from periodicity to randomness~-- occur in a segment of the aforementioned duration. 
To better understand how these mixed dynamics impact on circulance, we performed a simulation study using concatenations of stochastic dynamics with periodic or quasiperiodic or chaotic dynamics of varying durations and positions within a segment of fixed duration (cf. Figure~\ref{fig:mixed_dyn_circ_v5} left).
A sine wave served as periodic, two superimposed sine-waves with incommensurable frequencies ($f_2=f_1/\sqrt 2$) as quasiperiodic, and the classical H{\'e}non map~\citep{Henon1976} as chaotic dynamics.
We estimated $\Qoppa$ for a segment length $N=5120$ and varying contributions $F_{\rm mix}=N_{\rm mix}/N$ of the aforementioned non-stochastic dynamics with length $N_{\rm mix}$ (see Figure~\ref{fig:mixed_dyn_circ_v5} right).
In general, circulance indicates stochasticity ($\Qoppa \geq 16$) if non-stochastic dynamics occupy up to 50\,\% of a segment's duration ($F_{\mathrm{mix}} \lesssim 0.5$).
Circulance decreases with increasing occupancy rates and for $F_{\mathrm{mix}} \approx 1$ attains values indicative of the respective non-stochastic dynamics: $\Qoppa = 10$ for chaotic dynamics,  $\Qoppa = 2$ for quasiperiodic dynamics, $\Qoppa = 1$ for periodic dynamics.   
The different steepness of slopes seen for the non-stochastic dynamics allow us to derive an --~admittedly conservative~-- upper bound for circulance, namely $\Qoppa = 8$ (see inset in Figure~\ref{fig:mixed_dyn_circ_v5} right), below which we can safely identify quasiperiodic and periodic dynamics.
Since this criterion requires the latter dynamics to occupy at least 80\,\% of a segment's duration, we will neglect shorter-lasting oscillation in our analyses.

\subsection{Estimating power spectral densities in canonical EEG frequency bands}
\label{sect:power}
In order to facilitate a comparison between findings obtained with circulance and the spectral power density (PSD) in the canonical frequency bands~\citep{Babiloni2020IFCN} already mentioned in Section~\ref{sect:intro}, we Fourier-transformed data from each recording site and each \unit[20]{s}-long segment (NumPy's fft.rfft function; zero-padding to the next higher power of 2).
Eventually, we obtained the normalized PSD in the $\delta$-, $\vartheta$-, $\alpha$-, and $\beta$-bands after 7-point averaging of coefficients in the Fourier domain.

\section{Results}
\label{sect:results}
\begin{figure*}
	\centering
	\includegraphics[width=\linewidth]{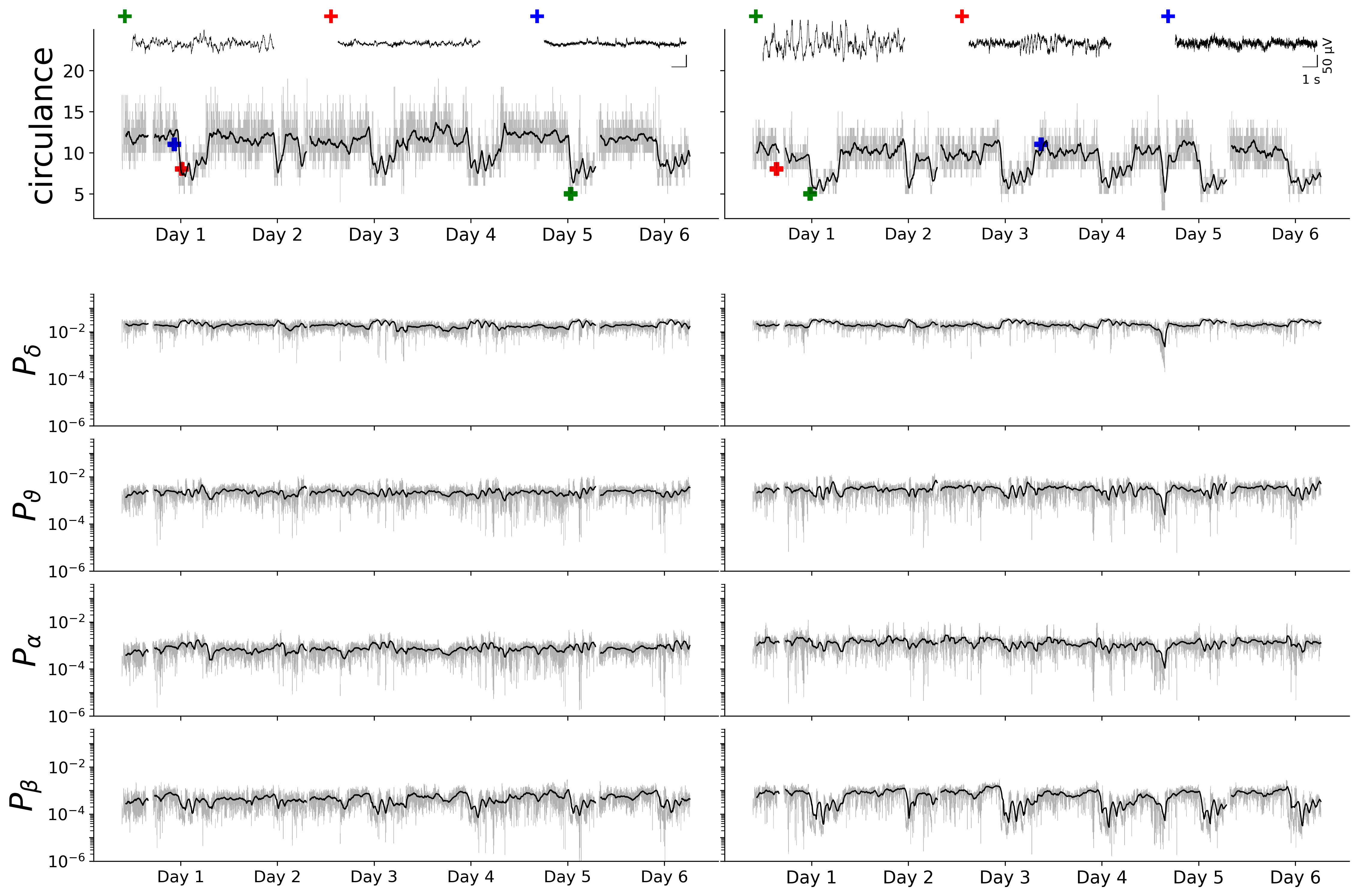}
	\caption{\revcom{Exemplary temporal evolutions (grey lines) of circulance (top; embedding dimension $d=5$) and power spectral densities $P$ in the $\delta$-, $\vartheta$-, $\alpha$-, and $\beta$-band (from second to last row) over different brain regions (left: anterior (F4); right: posterior (O1))} \revcom{of a representative subject (19 year old male subject admitted for long-term EEG for evaluation of migraine and risk for epilepsy; EEG without epileptiform discharges).} 
		\revcom{Smoothed temporal evolutions (moving average over 1 h) are shown as black lines. Discontinuities in the temporal evolutions are due to recording gaps or due to data containing strong artifacts.
		Tics on x-axes denote midnight.} \revcom{Temporal evolutions of circulance and power spectral densities for all subjects (with or without disorders of the central nervous system) were qualitatively similar. Insets on top show exemplary EEG traces (each of \unit[20]{s} duration) taken from the long-term recording at the marked points.}}
	\label{fig:allts}
\end{figure*}

We begin with demonstrating how circulance and the PSD in the canonical frequency bands from a single subject fluctuate over a period of several days (Fig.~\ref{fig:allts}).
All temporal evolutions of brain-oscillations-characterizing metrics demonstrate a clear dependence on the sleep-wake cycle~\citep{Lehnertz2021}. 
Circulance generally attains highest values during daytimes, and the decrease seen during nighttimes indicates the emergence of more regular, oscillatory activity during sleep~\citep{Potratzki2026}.
Circulance assumes, on average, lower values over posterior brain regions.

Across frequency bands (from the $\delta$- to the $\beta$-band), power spectral density $P$ follows, in general, a power-law. 
As expected, $P_{\delta}$ and $P_{\vartheta}$ attain highest values during nighttimes, while $P_{\beta}$ assumes higher values during daytimes. 
We observe elevated PSD values in the $\alpha$-band late in the evening and occasionally in the early afternoon, possibly related to afternoon naps. PSD fluctuations in the $\alpha$- and $\beta$-bands, and to a lesser extent also in the $\vartheta$-band, appear to be more pronounced over posterior brain regions.
PSD fluctuations in the $\delta$-band appear to be more widespread.

\begin{figure*}
	\centering    \includegraphics[width=\linewidth]{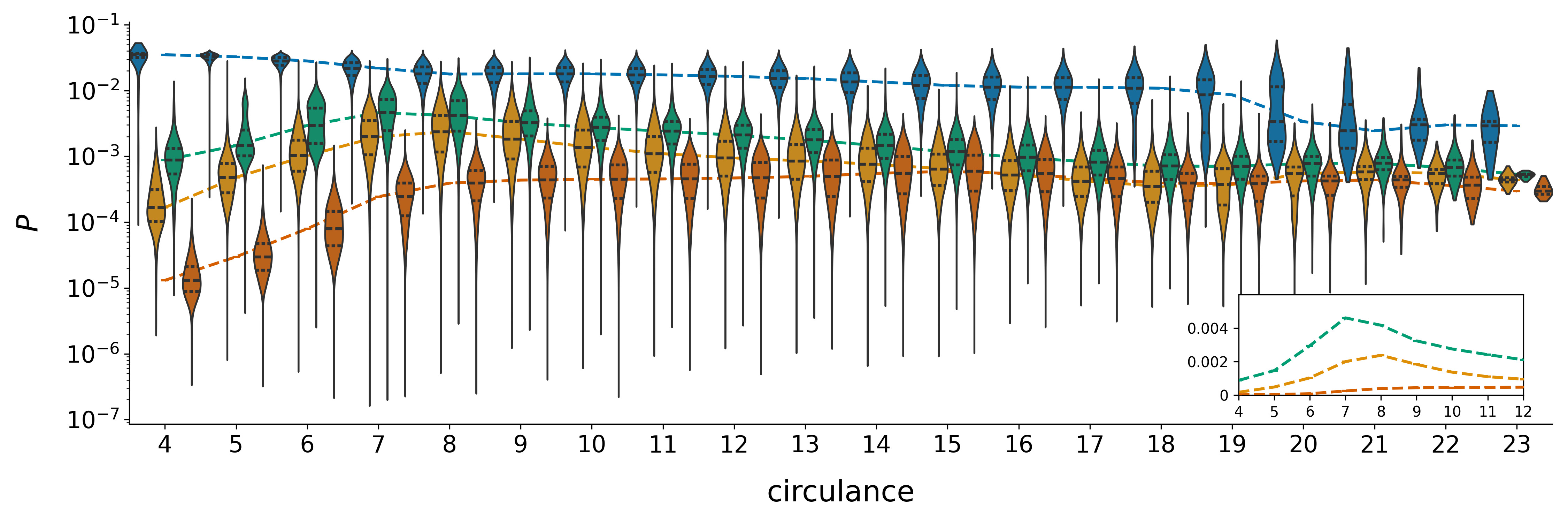}
	\caption{Distributions of power spectral densities in 
		$\delta$- (blue), $\theta$- (green), $\alpha$- (yellow), and $\beta$-bands (red) across circulance values. Data aggregates all subjects as wells as all recording sites and times.
		Each violin is drawn using a kernel density estimate of the underlying distribution. Black dashed lines indicate the first quartile, median, and the third quartile of the distributions. Whiskers indicate minimum and maximum values. Distributions are shifted around the integer circulance values to enhance readability.
		Colored dashed lines connect median PSD values and are for eye guidance only.
		The inset shows a zoom for median PSD values in the $\theta$-, $\alpha$-, and $\beta$-bands for a subset of circulance values ($\Qoppa \in [4,12]$). 
		Notably, we did not observe $\Qoppa<4$ for any subject at any recording site at any given time.
		}
	\label{fig:violins}
\end{figure*}

These exemplary observations do not point to a clear relationship between circulance and power spectral densities in the various frequency bands, which is also confirmed by group analyses.
Figure~\ref{fig:violins} shows 
distributions of frequency-band-related power spectral densities across circulance values from all subjects, recording sites and times.
We only observe slightly elevated PSD values in the $\vartheta$- and the $\alpha$-band that appear to be related to circulance values indicating quasiperiodic (and possibly chaotic) brain dynamics. 
This observation also holds if we only consider recordings during daytimes (6 a.m. -- 10 p.m.) or during nighttimes (10 p.m. -- 6 a.m.).

Our findings achieved so far suggest that the diurnal frequency of quasiperiodic and periodic brain dynamics is relatively low, and this pattern may also need to be considered as brain-region-specific.
The weak associations between circulance values indicative of quasiperiodic (and possibly chaotic) brain dynamics and particularly the PSD values in the $\vartheta$- and the $\alpha$-band may emphasize a prominence of temporo-parieto-occipital regions~\citep{niedermeyerlopesdasilva1993}, particularly during sleep.   

\begin{figure*}
	\centering
	\includegraphics[width=\linewidth]{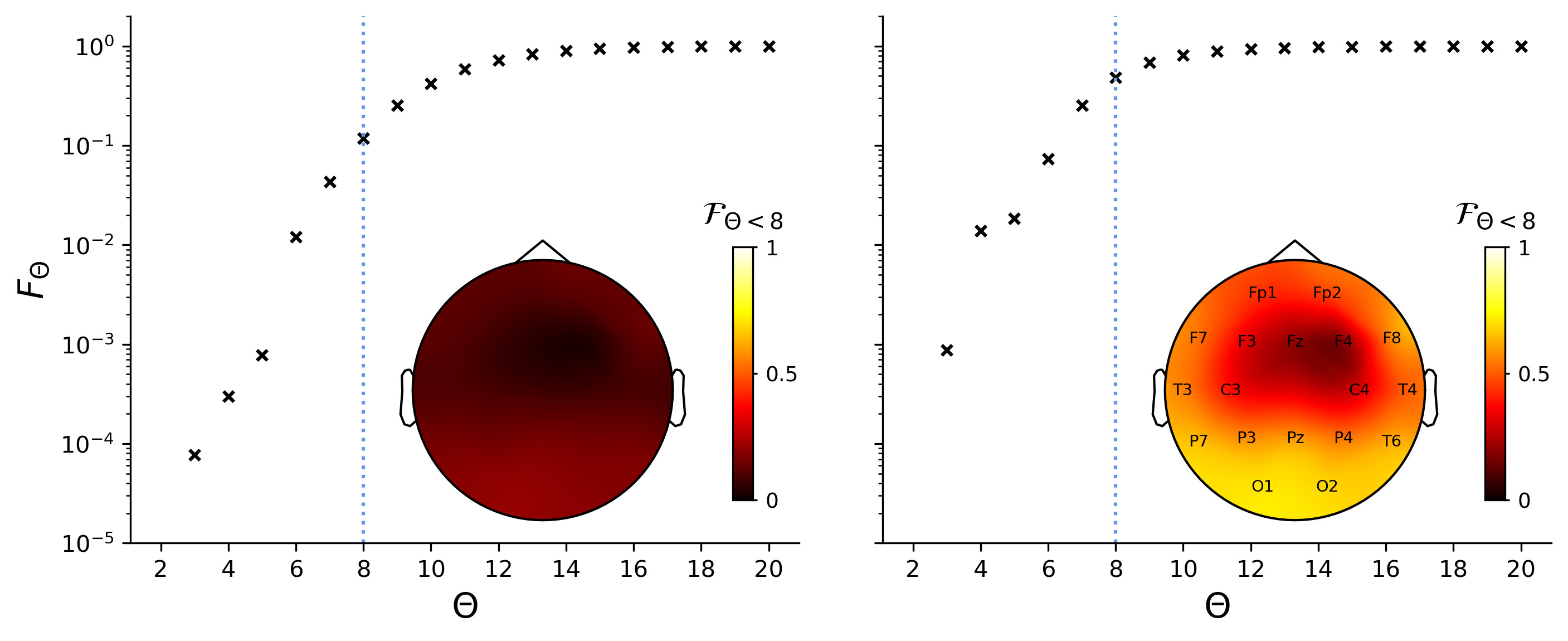}
	\caption{Fraction of circulance values ($F_\Theta$; black marker) that lie under a certain threshold $\Theta$. Data from daytime (left) and nighttime (right) recordings and from all subjects and all recording sites. 
		Insets shows the spatial distributions of the fraction of circulance values below the threshold $\Theta=8$ ($\mathcal{F}_{\Theta<8}$) for each recording site. 
	}
	\label{fig:frac_and_topo}
\end{figure*}

\begin{figure*}
	\centering
	\includegraphics[width=\textwidth]{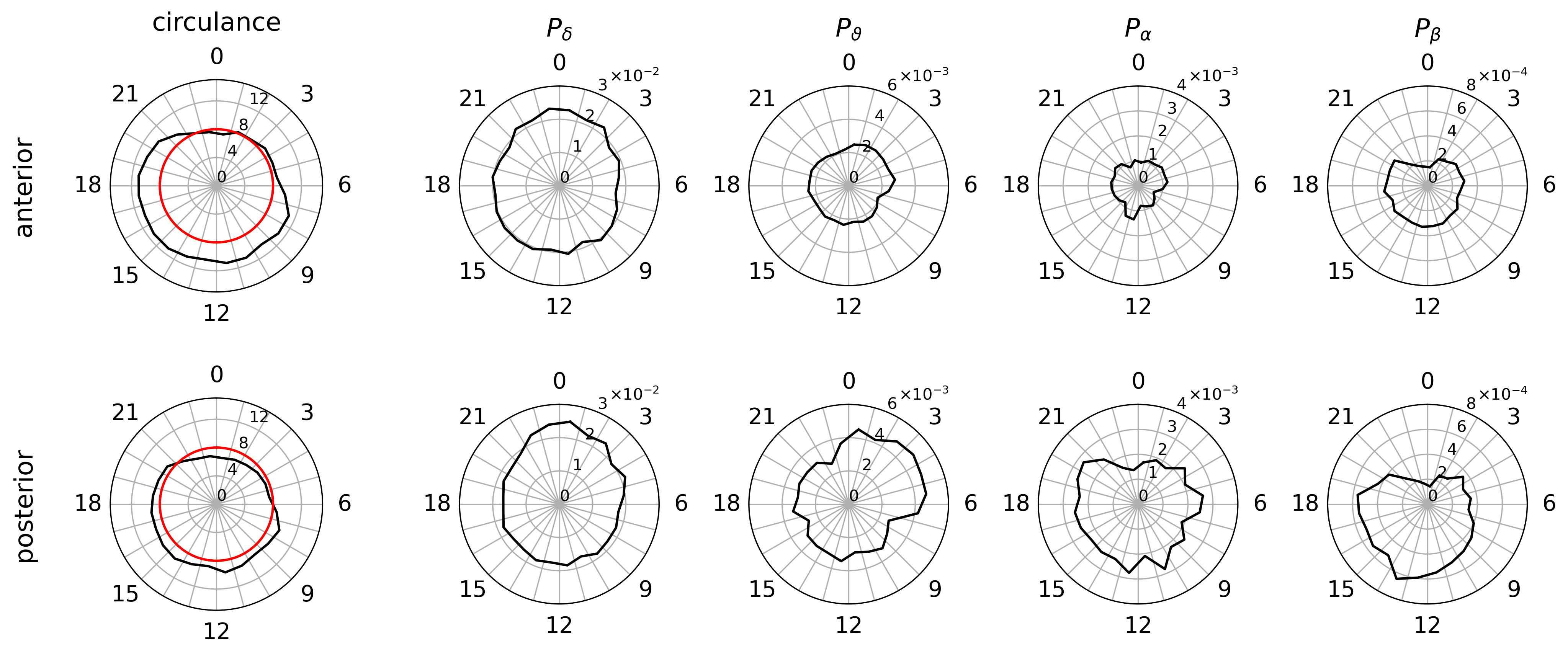}
	\caption{\revcom{Daily} distribution of circulance and power spectral densities $P$ in the $\delta$-, $\vartheta$-, $\alpha$-, and $\beta$-bands  (24 h bins; medians over all frontal (top row) and parieto-occipital (bottom row) brain regions). The red circle in the leftmost plots indicates the upper bound for circulance ($\Qoppa=8$) below which we can identify quasiperiodic and periodic brain dynamics. Data from all subjects.}
	\label{fig:all_polar}
\end{figure*}

As shown in Figure~\ref{fig:frac_and_topo}, the fraction of such low circulance values ($\Qoppa<8$) from all subjects and all recording sites, in general, amounts to about $11\,\%$ during daytimes and is elevated to $48\,\%$ during nighttimes. \revcom{These findings are consistently observed at the individual subject level (see Figure S1 of the Supplementary Material).} 
Focusing on the spatial distribution of quasiperiodic and periodic brain dynamics (see insets in Figure~\ref{fig:frac_and_topo}), we indeed observe indications for brain oscillatory dynamics during nighttimes and predominantly over parieto-occipital and to a lesser extent also over fronto-temporal regions.
Since no sleep-scoring was available for the subjects investigated here, we cannot
evaluate in detail the influence of different sleep stages.
Nevertheless, a time-resolved group analysis of indications for brain oscillatory dynamics within the \revcom{daily} cycle reveals quasiperiodic (and possibly chaotic) but never periodic brain dynamics solely during nighttimes confined to posterior (and sporadically also over anterior) brain regions (see Figure~\ref{fig:all_polar}). 
The observed nighttime period for these indications (from about 9 p.m. to about 6 a.m.) appears to follow the department's daily routine and might differ if brain dynamics is recorded in different settings.
Power spectral density alterations within the \revcom{daily} cycle and their relationship to different brain regions are consistent with previous observations~\citep{niedermeyerlopesdasilva1993} and highlight, in particular, the lower-frequency activities ($\delta$- and $\vartheta$-band) during sleep and the higher-frequency activities ($\alpha$- and $\beta$-band) during wakefulness.

\section{Conclusions}
\label{sect:conclusion}
We investigated frequency and spatial distribution of non-random --~that is, periodic, quasi-periodic, or possibly chaotic~-- oscillations in the human brain during the daily cycle. 
To this end, we analyzed multi-day, multi-channel EEG recordings from nine subjects using our recently proposed metric circulance that positions a time series along a continuous spectrum from periodicity to randomness. 
We observed \revcom{sustained} oscillatory brain dynamics to occur predominantly during nighttimes over bilateral temporo-parieto-occipital brain regions. 
Importantly, these oscillations were classified as quasiperiodic and possibly chaotic, but never as periodic.
Our results thus suggest that referring to these brain oscillations as brain rhythms would be misleading.

There might have been some methodological issues that led to these observations.
One important issue may be due to our selection of the length of an analysis window (20 s), which we chose as compromise between the required statistical accuracy for the estimation of circulance and approximate stationarity of the brain within a window length.
We note though that we achieved similar findings for shorter analysis windows (10 s; \revcom{see Figures S2 and S3 in the Supplementary Material}).
Another limitation could be due to physical properties of the tissue, which can affect oscillatory dynamics in scalp-EEG recordings in a linear and nonlinear way~\citep{Nunez2006}.
We therefore applied the same steps of analysis to exemplary multichannel, multiday intracranial EEG recordings from a subject undergoing presurgical evaluation of medically refractory focal mesial temporal lobe epilepsy. 
The data were part of an earlier study~\citep{Lehnertz2016} and were sampled bilaterally from intrahippocampal depth
electrodes and from subdural strip-electrodes that covered mesial and basal aspects of the temporal lobes.
When omitting electrographic clinical and subclinical seizure activities, we observed a comparable spectrum of circulance values alongside a comparable \revcom{daily} distribution (data not shown).

Although these additional studies have certainly helped to better understand the most important influencing factors, we cannot rule out the possibility of other, as yet unknown effects (e.g. specifics of the recording technique, inductive or suppressive effects of medication, trauma and/or anatomical inter-individual differences) on brain oscillations.
Nevertheless, the sparseness of both \revcom{sustained} periodic and quasiperiodic brain
oscillations calls for reconsidering their claimed relevance to our understanding of (patho-)physiological brain functions and highlights the necessity to improve comprehension of \revcom{non-oscillatory} brain dynamics.

\section*{Acknowledgments}
The authors acknowledge support from the Verein zur Foerderung der Epilepsieforschung Bonn (e.V.).
\section*{Declaration of competing interest}
The authors declare that the research was conducted in the absence of any commercial or financial relationships that could be construed as a potential conflict of interest.

\section*{Data availability}
The datasets presented in this article are not readily available because they contain information that could compromise the privacy of research participants.
Requests to access the datasets should be directed to the corresponding author. 

%

\end{document}